\documentclass[aps,prb,reprint,superscriptaddress,longbibliography,floatfix]{revtex4-2}
\usepackage{amsmath,amssymb,bm,graphicx,booktabs}
\usepackage[colorlinks=true,allcolors=black]{hyperref}
\newcommand{\kb}{k_{\rm B}}
\newcommand{\D}{\mathcal D_B}
\newcommand{\sgn}{\operatorname{sgn}}

\newcommand{\sfun}{\mathcal S}

\begin{document}
\title{Floquet-Controlled Topological Magnetothermodynamics in Haldane Model Materials: Role of Zeroth Landau Levels and Spectral Asymmetry}
\author{Muzamil Shah}
\email{muzamil@qau.edu.pk}
\affiliation{Department of Physics, Quaid-e-Azam University, Islamabad, Pakistan}
\date{December 21, 2026}
\begin{abstract}
We investigate the electronic magnetothermodynamics of Haldane-type materials subjected to a perpendicular magnetic field and off-resonant circularly polarized radiation. Within an effective-equilibrium formulation, we show that the field-antisymmetric entropy and heat capacity at fixed chemical potential originate exclusively from the spectral asymmetry of the zeroth Landau levels. Trivial and Chern insulators with identical zero-field Dirac dispersions and higher Landau spectra exhibit identical thermal responses at fixed chemical potential at the gap center, whereas finite doping reveals an antisymmetric entropy profile in the Chern phase. In the resolved-level limit, its extremal magnitude approaches $\kb\ln 2$ per flux quantum. We derive an entropy first-moment sum rule proportional to the light-renormalized Haldane mass and recover the Chern-number density response in the low-temperature insulating limit. At fixed excess density, the chemical potential readjusts upon field reversal, restoring equality of the entropy at neutrality. In silicene, the interplay of the staggered potential, intrinsic spin--orbit coupling, and Floquet mass produces distinct spin--valley thermal contributions across the parent topological phases. For MoS$_2$ and WS$_2$, the valence-only spin--orbit model yields a twofold conduction-to-upper-valence entropy peak ratio in the resolved-level limit without a Chern transition. Independent zero-field lattice Floquet calculations corroborate optical Chern switching. These results establish field-antisymmetric thermodynamics as a diagnostic of Dirac spectral asymmetry, distinct from a quantized topological response, in the weak-field and effectively thermalized off-resonant regime.

\end{abstract}
\maketitle
\section{Introduction}
The experimental isolation of graphene stimulated extensive investigations of the electronic properties of two-dimensional crystals whose low-energy excitations are described by Dirac Hamiltonians \cite{novoselov,castro}. In a honeycomb lattice, the two inequivalent valleys carry opposite chiralities, so the symmetry of a perturbation that opens a gap is as important as its magnitude. Whereas an inversion-breaking sublattice potential generates a valley-even Dirac mass, a time-reversal-breaking perturbation can generate a valley-odd mass. These two mass configurations may possess identical excitation spectra but distinct Berry curvatures and topological invariants. The quantization of the Hall conductivity in terms of the Chern number \cite{tknn} and the subsequent proposal by Haldane of a Chern insulator in the absence of net magnetic flux through a unit cell \cite{haldane} established the fundamental role of this distinction. The Haldane model attributes the nontrivial topology to complex next-nearest-neighbor hopping, whose contribution competes with the staggered sublattice potential. In the spinful extension introduced by Kane and Mele, intrinsic spin--orbit coupling (SOC) generates opposite Haldane masses in the two spin sectors, giving rise to the quantum spin Hall (QSH) phase \cite{kane,kanez2}. These models provide a common framework for understanding two-dimensional topological insulators \cite{hasan,qi,ren} and the Berry-phase contributions to their electronic response \cite{xiao}. Experimental realizations of the quantum anomalous Hall effect in a magnetic topological insulator and of the Haldane Hamiltonian in an ultracold atomic lattice demonstrate the broader relevance of this mass-controlled topology \cite{chang,jotzu}.

The massive Dirac description is particularly useful for establishing connections between different classes of hexagonal monolayers. Buckled group-IV materials, including silicene, germanene, and stanene, possess intrinsic SOC and a finite vertical displacement between their sublattices \cite{liu,liu2,ezawafield,ezawaphase,stanene}. A perpendicular electric field consequently introduces a staggered mass that competes with SOC and enables selective gap closing in individual spin--valley sectors. In the spin-conserving limit, this competition produces a transition between the QSH and conventional band-insulating phases, with characteristic signatures in optical and magneto-optical response functions \cite{tabert,tabertLL}. A related Dirac Hamiltonian describes monolayer transition-metal dichalcogenides (TMDCs), in which inversion asymmetry and strong atomic SOC lead to spin--valley coupling \cite{xiaoTMD,liuTMD,xuTMD,schaibley,kormanyos,kormanyosCorr}. The emergence of a direct gap in monolayer MoS$_2$ and the valley-dependent optical selection rules have been demonstrated experimentally \cite{mak,splendiani,makvalley,zeng}. Unlike the minimal Kane--Mele Hamiltonian, the TMDC model contains a spin--valley-dependent scalar energy offset in addition to the Dirac mass. Although the scalar term does not modify the eigenspinors of a given sector, it changes the relative occupation of different sectors at a common chemical potential and is therefore indispensable for electronic thermodynamics. In Ref.~\cite{shah}, the modified Haldane Hamiltonian was employed to describe the optical conductivities and photonic spin Hall response of trivial and topological insulators, buckled Xenes, and TMDC monolayers within a unified framework. Here we use the same material classification to investigate the thermodynamic consequences of their valley-dependent mass structure.

Periodic electromagnetic driving provides a means of controlling the mass structure independently of static inversion breaking. The coupling of circularly polarized radiation to electronic hopping generates time-reversal-breaking terms in an effective Hamiltonian, as established in early studies of light-induced Hall responses and Floquet topological insulators \cite{oka,kitagawa,lindner,ezawa}. In general, the topology of a periodically driven system is not exhausted by the Chern numbers of its quasienergy bands: micromotion and the topology associated with different quasienergy gaps may also be relevant \cite{rudner,rudreview}. In the high-frequency, off-resonant regime, the leading effects of irradiation can be described through a systematic expansion in inverse drive frequency \cite{goldman,goldmanErr,mikami,mikamiErr,eckardt}. Experimental observations of Floquet--Bloch states by time-resolved photoemission further motivate the investigation of optically dressed electronic spectra \cite{wangfloquet,mahmood}. For massive Dirac fermions, the leading circular-drive correction is odd under both valley exchange and reversal of helicity. It therefore reinforces or opposes the intrinsic Haldane mass and enables a change in the relative mass signs without varying the staggered potential. The resulting band inversion suggests a route to controlling the thermodynamic response of topological materials. However, the connection between a dressed spectrum and thermodynamics is not automatic. Quasienergies are defined modulo the photon energy, and Floquet replicas must not be counted as independent statistical states. Moreover, a Fermi distribution of effective energies is justified only under appropriate preparation or system--bath conditions \cite{shirai}. In this work, electronic thermodynamics refers to an effectively thermalized off-resonant Hamiltonian, rather than to a general driven steady state.

A perpendicular magnetic field provides a direct means of resolving the distinction between valley-even and valley-odd Dirac masses. The unconventional Landau quantization of graphene, including its zeroth Landau level, is reflected in the anomalous integer quantum Hall sequence \cite{gusynin,zhanggraph,novoselovQHE}. For a massive Dirac cone, the energies of the paired higher Landau levels depend on the magnitude of the mass, whereas the unpaired zeroth level depends on its sign, the valley chirality, and the magnetic-field orientation. In silicene, the combined electrical and SOC masses result in a spin--valley-resolved Landau spectrum \cite{tabertLL}. In TMDCs, the interplay of SOC and magnetic quantization produces valley-dependent level sequences, as demonstrated by multiband calculations and measurements in WSe$_2$ and MoS$_2$ \cite{kormanyosLL,wseLL,pisoni}. These observations motivate a thermodynamic analysis of the unpaired levels. In particular, the absence of mass-sign information in the energies of the paired Landau levels suggests that a field-reversal protocol can suppress their thermodynamic contributions while retaining the information encoded in the zeroth-level spectral asymmetry.

Thermodynamic signatures of band edges and topological transitions have been investigated in several Dirac materials. The differential entropy per particle, $s=(\partial S/\partial N)_T$, exhibits characteristic features associated with changes in the density of states \cite{tsaran,galperin}; in germanene it has been proposed as a probe of the transition between topological and trivial phases \cite{grassano}. Magnetic thermodynamics of silicene and differential entropy in crossed electric and magnetic fields have also been studied \cite{abdi,crossed}. For monolayer jacutingaite, predicted to be a QSH insulator \cite{marrazzo}, recent work examined the electrical and optical control of electronic heat capacity and Pauli susceptibility across topological phases \cite{phong}. Furthermore, proximity-induced spin-polarized magnetocaloric effects have been investigated in MoTe$_2$/EuO heterostructures \cite{mce}. These studies establish the sensitivity of thermal observables to changes in the electronic spectrum. They also raise a more restrictive question: can two phases with different topology be distinguished thermodynamically when their excitation gaps and paired Landau spectra coincide? A change in entropy or heat capacity induced by a change in gap magnitude is not, by itself, evidence of a topological transition. The total entropy considered here is also distinct from the differential entropy per particle discussed in Refs.~\cite{tsaran,galperin,grassano,crossed}. A complementary thermodynamic connection to topology is provided by the St\v{r}eda relation and the chemical-potential dependence of orbital magnetization \cite{streda,xiaoMag,thong,ceresoli}. These relations furnish a benchmark against which a spectral-asymmetry diagnostic can be assessed.

In the present work, we investigate the magnetic-field-antisymmetric electronic entropy and heat capacity of Haldane-type materials at fixed chemical potential and light helicity. We first consider trivial and Chern insulators with identical continuum dispersions at zero field and identical paired Landau levels at finite field. We demonstrate that field reversal isolates the unpaired zeroth-level contributions and derive a first-moment sum rule that relates the entropy imbalance to the effective Haldane mass. The corresponding density response recovers the parent Chern number in the low-temperature insulating limit. We examine the effects of temperature, energy broadening, and the choice of thermodynamic ensemble, and establish the distinction between an isothermal field-reversal entropy change and an adiabatic cooling response. The zero-field optical mass inversion is independently examined by lattice Floquet evolution and the discrete Berry-curvature method \cite{fukui}. We then extend the analysis to silicene, where competing electric, intrinsic SOC, and optical masses resolve the spin--valley sectors, and to MoS$_2$ and WS$_2$, where scalar offsets and unequal zeroth-level multiplicities produce different thermal responses near the valence and conduction edges. The latter provides a reference in which time-reversal breaking generates a finite field-odd entropy without a Chern transition. Our analysis thus identifies both the information accessible through field-reversal thermodynamics and the conditions under which it cannot uniquely determine band topology.

The paper is organized as follows. Section II introduces the modified Haldane model, the effective Floquet Hamiltonian, and the Landau-level thermodynamic formalism. The comparison of topological and trivial insulators is presented in Sec.~III. Sections IV and V address silicene and TMDC monolayers, respectively. The principal findings are summarized in Sec.~VI.

\section{Theoretical model and thermodynamic formalism}
\subsection{Modified Haldane Hamiltonian}
We consider the modified Haldane Hamiltonian of Ref.~\cite{shah}, defined on a honeycomb lattice with nearest-neighbor and complex next-nearest-neighbor hopping,
\begin{align}
H=&-t_1\sum_{\langle i,j\rangle}c_i^\dagger c_j
+t_2\sum_{\langle\!\langle i,j\rangle\!\rangle}e^{i\nu_{ij}\phi}c_i^\dagger c_j\nonumber\\
&+M\sum_i\chi_i c_i^\dagger c_i,
\end{align}
where the directed hopping sums include the Hermitian-conjugate processes. The parameters $t_1$ and $t_2$ denote the nearest- and next-nearest-neighbor hopping amplitudes, respectively, $\chi_i=\pm1$ distinguishes the two sublattices, and $\nu_{ij}=\pm1$ specifies the sense of circulation associated with the complex hopping phase $\phi$. Expansion about the inequivalent valleys $\tau=\pm1$ yields the low-energy Hamiltonian
\begin{equation}
H_\tau=-\lambda\sigma_0+\hbar v_F(\tau k_x\sigma_x+k_y\sigma_y)+\Delta_\tau\sigma_z,
\end{equation}
Here $v_F=3at_1/(2\hbar)$, $a$ is the nearest-neighbor bond length, and $\sigma_0$ and $\sigma_{x,y,z}$ are the identity and Pauli matrices in the sublattice basis. The scalar offset is $\lambda=3t_2\cos\phi$, and the valley-dependent Dirac mass is $\Delta_\tau=M-\tau m_H$, with $m_H=3\sqrt3t_2\sin\phi$. The band energies are $E_\eta=-\lambda+\eta\sqrt{(\hbar v_Fk)^2+\Delta_\tau^2}$, where $\eta=\pm1$ labels the conduction and valence bands. Although the spectrum depends on $\Delta_\tau^2$, the Berry curvature is sensitive to the sign of the mass. With the Berry connection defined as $i\langle u|\nabla_k u\rangle$, the curvature of the occupied Dirac band is
\begin{equation}
\mathcal B_{-,\tau}(\bm k)=\frac{\tau(\hbar v_F)^2\Delta_\tau}{2[(\hbar v_Fk)^2+\Delta_\tau^2]^{3/2}}.
\end{equation}
Integration over each continuum valley gives $C_\tau=\tau\sgn(\Delta_\tau)/2$. The sum $C=\sum_\tau C_\tau$ is the integer Chern number of the occupied zero-field lattice band in the gapped regime with the Haldane ultraviolet completion. Consequently, opposite valley mass signs yield $|C|=1$, whereas equal signs yield $C=0$.

\subsection{Off-resonant irradiation}
We apply a uniform perpendicular magnetic field $B$ and circularly polarized radiation of angular frequency $\omega$. Taking $e>0$ as the magnitude of the electron charge, the vector potentials in the Landau gauge are $\bm A_B=(0,Bx,0)$ and $\bm A_L=A_0(\cos\omega t,\xi\sin\omega t,0)$, where $\xi=\pm1$ specifies the helicity. Minimal coupling defines $\bm\Pi=\bm p+e\bm A_B$ and the time-dependent perturbation $V(t)=g[\tau\sigma_x\cos\omega t+\xi\sigma_y\sin\omega t]$, with $g=ev_FA_0$. Using the Fourier convention $H(t)=\sum_jH_je^{ij\omega t}$, the nonzero drive components are $H_{\pm1}=g(\tau\sigma_x\mp i\xi\sigma_y)/2$. The Pauli-matrix commutation relation gives
\begin{equation}
[H_{+1},H_{-1}]=-\tau\xi g^2\sigma_z.
\end{equation}
To leading order in the inverse-frequency expansion, the effective Hamiltonian is $H_0+[H_{+1},H_{-1}]/(\hbar\omega)$ \cite{goldman,goldmanErr,mikami,mikamiErr,eckardt}. Hence,
\begin{align}
H_\tau^{\rm eff}=&-\lambda\sigma_0+v_F(\tau\Pi_x\sigma_x+\Pi_y\sigma_y)+d_\tau\sigma_z,\\
d_\tau=&M-\tau h,\quad h=m_H+\xi\lambda_\omega,\\
\lambda_\omega=&g^2/(\hbar\omega).
\end{align}
The quantity $h$ denotes the effective Haldane mass, whereas Planck's constant is written as $h_{\rm P}=2\pi\hbar$. The correction $\xi\lambda_\omega$ has the symmetry of the intrinsic Haldane term, so reversing the helicity reverses its contribution to the valley masses. The effective Hamiltonian retains the leading inverse-frequency correction and neglects terms of order $\omega^{-2}$ and drive-induced lattice dispersion renormalization. Its applicability requires a sufficiently weak dimensionless Peierls amplitude and off-resonant driving at high frequency relative to the relevant spectral scales. A bounded lattice calculation is used below to test the zero-field Floquet transition. The boundaries $M=\pm h$ separate the zero-field phases with $C=0$ and $C=\pm1$ [Fig.~\ref{fig1}(a)]. At finite $B$, these labels refer to the parent zero-field phase; they do not designate independently calculated magnetic Bloch invariants.
\subsection{Landau quantization and spectral asymmetry}
For $B>0$, the kinetic momenta satisfy $[\Pi_x,\Pi_y]=-i\hbar eB$. Introducing the magnetic length $l_B=\sqrt{\hbar/(eB)}$ and the ladder operator $a_B=l_B(\Pi_x-i\Pi_y)/(\sqrt2\hbar)$ gives $[a_B,a_B^\dagger]=1$. The Hamiltonian at the $K$ valley can therefore be expressed as
\begin{equation}
H_++\lambda=\begin{pmatrix}d_+&\varepsilon_B a_B\\\varepsilon_B a_B^\dagger&-d_+\end{pmatrix},\quad \varepsilon_B=\sqrt2\hbar v_F/l_B.
\end{equation}
For $n\ge1$, the Landau spinor $(u|n-1\rangle,v|n\rangle)^T$ reduces the eigenvalue problem to a $2\times2$ matrix with diagonal entries $\pm d_+$ and off-diagonal coupling $\varepsilon_B\sqrt n$. The unpaired state $(0,|0\rangle)^T$, annihilated by $a_B$, has energy $-d_+$ relative to the scalar offset. At $K'$ the ladder operators are interchanged, up to signs, and the unpaired state occupies the opposite sublattice. Reversal of the magnetic field interchanges the ladder operators at each valley. Restoring the scalar energy offset, the spectrum for either orientation of the field is
\begin{align}
E_{n,\eta}^\tau&=-\lambda+\eta\sqrt{d_\tau^2+n\varepsilon_B^2},\quad n\ge1,\label{eqLL}\\
E_0^\tau&=-\lambda-\tau\sgn(B)d_\tau.\label{eqzero}
\end{align}
Here $\varepsilon_B=v_F\sqrt{2e\hbar |B|}$, and each physical Landau level has a degeneracy per unit area $\D=e|B|/h_{\rm P}$. In contrast to the paired levels of Eq.~(\ref{eqLL}), the zeroth level in Eq.~(\ref{eqzero}) occurs only once per valley and guiding center. Its position relative to the gap center depends on the product of the field orientation, valley chirality, and mass sign. At fixed masses, the orbital field changes the degeneracy of this level but not its energy in the minimal Dirac approximation.

\subsection{Thermodynamic formulation}
We consider noninteracting electrons described by the effective Hamiltonian in thermal equilibrium with a reservoir at temperature $T$ and chemical potential $\mu$. For an irradiated material, the assumption requires a preparation or bath coupling compatible with effective thermalization; high-frequency driving alone does not establish Floquet--Gibbs occupations \cite{shirai}. The statistical sum is taken over physical dressed states and excludes redundant Floquet replicas. The filled valence sea of the unbounded Dirac model requires regularization. The entropy and heat capacity converge directly, whereas the odd thermodynamic potential is defined by a symmetric half-filling subtraction. The absolute orbital magnetization, including its field-even vacuum contribution, requires an ultraviolet lattice completion.

For a Landau level of energy $E_j$, we introduce the dimensionless detuning $x_j=(E_j-\mu)/(\kb T)$, the Fermi function $f(x)=(1+e^x)^{-1}$, and the thermal occupation kernel $w(x)=f(x)[1-f(x)]$. The entropy of a single fermionic state, in units of $\kb$, is
\begin{equation}
\sfun(x)=-f\ln f-(1-f)\ln(1-f)
=\ln(1+e^{-x})+xf(x).
\end{equation}
The function $\sfun(x)$ is even in detuning and satisfies $\sfun'(x)=-xw(x)$. Its maximum $\ln 2$ occurs at half occupation. The grand potential per unit area, prior to vacuum subtraction, is $\Omega=-\D\kb T\sum_j\ln(1+e^{-x_j})$. Using $S=-(\partial_T\Omega)_{\mu,B}$ and $C_{\mu,B}=T(\partial_T S)_{\mu,B}$, and defining the excess carrier density relative to half filling, we obtain
\begin{align}
S/(\D\kb)&=\sum_j\sfun(x_j),\\
C_{\mu,B}/(\D\kb)&=\sum_jx_j^2w(x_j),\\
n_{\rm ex}/\D&=\sum_j[f(x_j)-1/2],\label{eqdens}\\
(\partial_\mu n_{\rm ex})_{T,B}&=\frac{\D}{\kb T}\sum_jw(x_j).
\end{align}
In Eq.~(\ref{eqdens}), the conduction and valence contributions of each paired level are combined before removing the Landau-index cutoff. This symmetric prescription counts each zeroth level once and retains the low-energy St\v{r}eda density response. Quantitative absolute carrier densities require matching the subtraction to the lattice background.

At fixed excess density, the chemical potential varies with temperature. Eliminating this variation by a Legendre transformation of the grand potential gives the heat capacity
\begin{equation}
\frac{C_{N,B}}{\D\kb}=\sum_j x_j^2w_j-\frac{(\sum_j x_jw_j)^2}{\sum_jw_j}.
\end{equation}
The second term follows from the constraint $dn_{\rm ex}=0$ and the identity $(\partial_T n_{\rm ex})_\mu=\D\sum_j x_jw_j/T$. The expression is a nonnegative weighted variance and differs from the fixed-chemical-potential heat capacity. In all field-reversal calculations the masses, irradiation helicity, and field magnitude are held fixed. Simultaneous reversal of the radiation helicity and magnetic field would instead correspond to a different symmetry operation.

\section{Topological and trivial insulators}
\begin{figure*}[t]
\includegraphics[width=.88\textwidth]{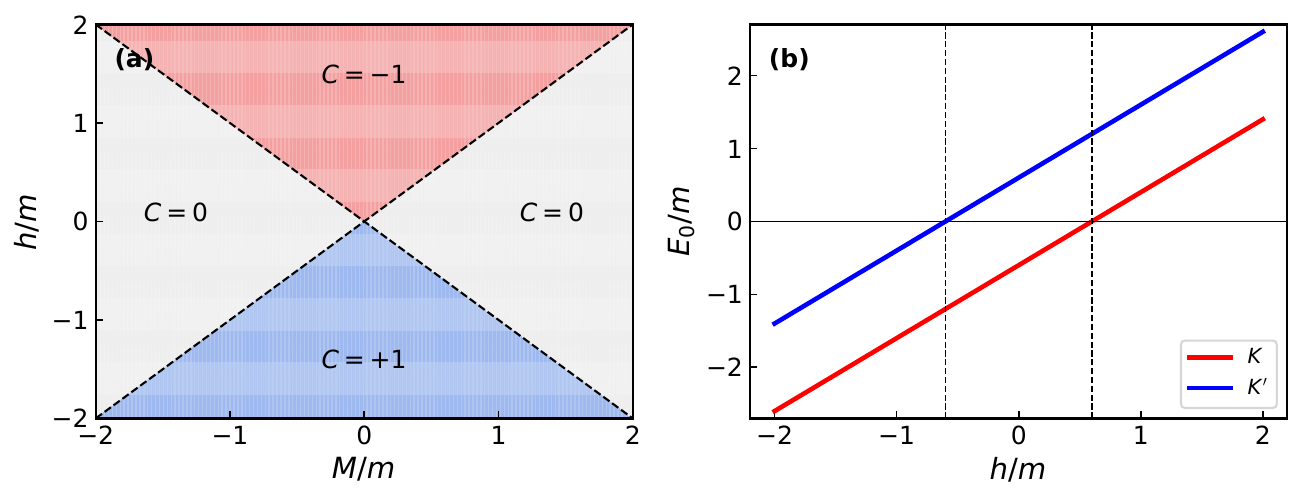}
\caption{(a) Parent zero-field phase diagram as a function of the staggered mass $M$ and effective Haldane mass $h$; $m$ is a positive reference energy. (b) Zeroth Landau levels versus $h$ for $M=0.6m$, $B>0$, and $\lambda=0$. Dashed vertical lines mark mass inversion.}
\label{fig1}
\end{figure*}

\begin{figure*}[t]
\includegraphics[width=.96\textwidth]{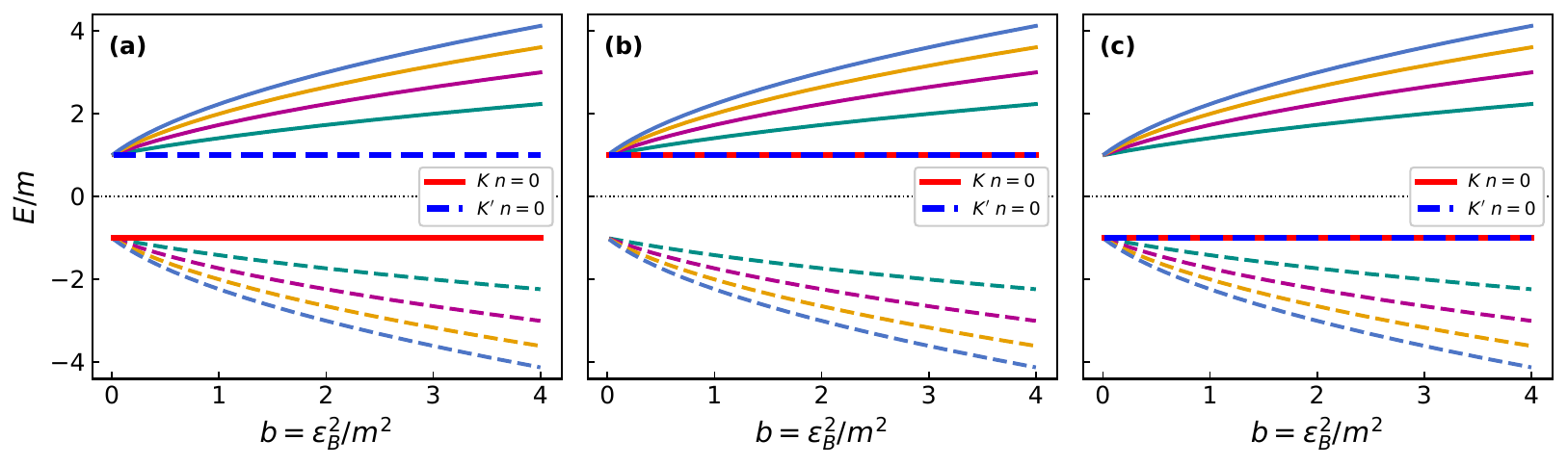}
\caption{Landau spectra for the equal-gap reference states: (a) trivial $(M,h)=(m,0)$; (b) Chern $(0,m)$, $C=-1$; (c) Chern $(0,-m)$, $C=+1$. Teal, magenta, gold, and light-blue dispersive curves denote $n=1,2,3,4$, respectively (solid conduction, dashed valence), each degenerate between valleys; bold red and dashed blue denote the zeroth levels. Here $B>0$ and $b=\varepsilon_B^2/m^2$.}
\label{fig2}
\end{figure*}
Figure~\ref{fig1}(a) shows the zero-field phase diagram as a function of $M$ and $h$. The boundaries $M=\pm h$ correspond to a vanishing Dirac mass at one of the valleys. In the region $|h|>|M|$, the masses have opposite signs, and the two valley Berry curvatures yield contributions of the same sign to the integrated Chern number. For $|M|>|h|$, the valley contributions cancel. As shown in Fig.~\ref{fig1}(b), the mass inversions manifest themselves in the spectral flow of the zeroth Landau levels, each of which crosses the gap center at the corresponding phase boundary. The higher Landau levels, in contrast, do not retain the sign of the Dirac mass.

To separate the effects of mass inversion from those of a change in excitation energy, we compare reference states with $\lambda=0$ and equal mass magnitude $m>0$. The trivial state $(M,h)=(m,0)$ and the Chern states $(0,\pm m)$ have identical zero-field continuum dispersions, $E_\eta(k)=\eta\sqrt{(\hbar v_F k)^2+m^2}$. Figure~\ref{fig2}(a) shows that the trivial state has one zeroth level on each side of the gap center. Reversing $B$ exchanges their valley assignment without changing the set of energies. In Fig.~\ref{fig2}(b), the mass inversion at one valley places both zeroth levels above the gap center for $B>0$. Reversing the effective Haldane mass instead places both levels below the gap center [Fig.~\ref{fig2}(c)]. This redistribution is absent from the paired Landau spectrum: the higher conduction and valence branches coincide for the three reference states and disperse away from the gap center with increasing field. The comparison therefore isolates the thermodynamic consequences of spectral asymmetry at fixed excitation gap. The equivalence of the spectra refers to the continuum Dirac cones, not to the complete zero-field lattice dispersions.

\subsection{Field-antisymmetric thermodynamic response}
We define the component of a thermodynamic observable $X$ that is odd under field reversal as $X_{\rm odd}(B)=[X(B)-X(-B)]/2$, taking $B>0$. At fixed $T$ and $\mu$, the contributions from every paired Landau level cancel because Eq.~(\ref{eqLL}) is invariant under $B\rightarrow-B$ and the degeneracy depends only on $|B|$. The remaining entropy is determined entirely by the zeroth levels. Defining $\bar\mu=\mu+\lambda$ and $z_\tau=-\tau d_\tau$, we obtain
\begin{align}
\frac{S_{\rm odd}}{\D\kb}=&\frac12\sum_\tau\left[\sfun\left(\frac{z_\tau-\bar\mu}{\kb T}\right)\right.\nonumber\\
&\left.-\sfun\left(\frac{-z_\tau-\bar\mu}{\kb T}\right)\right].\label{eqodd}
\end{align}
The corresponding fixed-$\mu$ heat-capacity expression follows upon replacing $\sfun(x)$ by $x^2w(x)$. Because both kernels are even in their argument, the odd thermal response vanishes at $\bar\mu=0$ irrespective of the masses. For $h=0$, the opposite valley contributions cancel at arbitrary chemical potential, as required by time reversal. A finite Haldane mass, however, can yield an odd response even within the trivial region $0<|h|<|M|$. Consequently, a nonzero $S_{\rm odd}$ identifies a spectral imbalance under field reversal but is neither necessary nor sufficient for a nonzero Chern number.

\begin{figure*}[t]
\includegraphics[width=.85\textwidth]{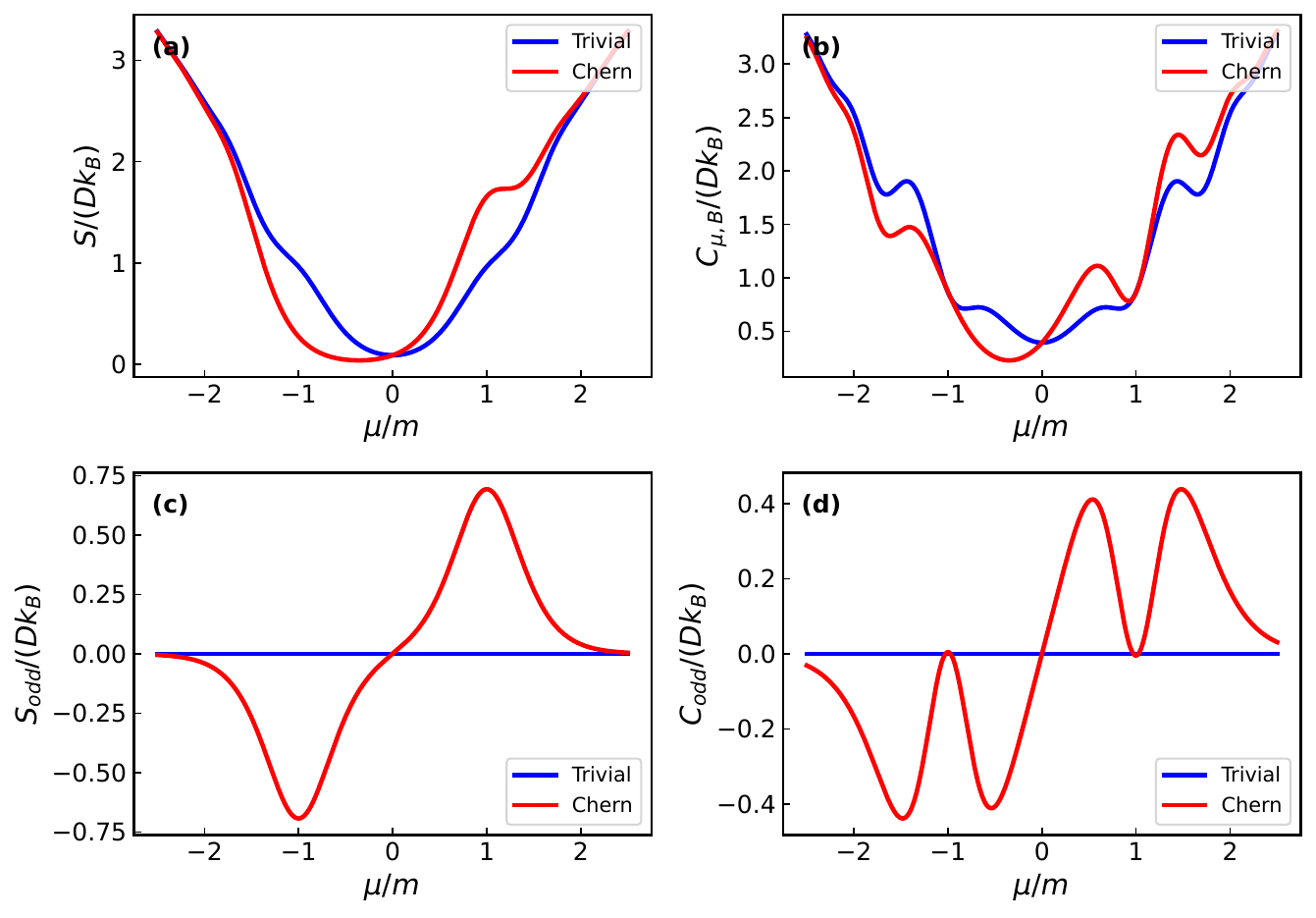}
\caption{Full Landau-level thermodynamics for matched trivial ($M=m,h=0$) and Chern ($M=0,h=m$) insulators at $b=2$ and $\kb T=0.2m$. (a) Entropy and (b) fixed-$\mu$ heat capacity at $B>0$. (c),(d) Field-odd components; higher-level contributions cancel exactly. Curves are continuum sums with 200 positive-index levels per valley, with both branches retained.}
\label{fig3}
\end{figure*}
For the matched Chern state, Eq.~(\ref{eqodd}) simplifies to
\begin{equation}
\frac{S_{\rm odd}}{\D\kb}=\sfun\left(\frac{m-\mu}{\kb T}\right)-\sfun\left(\frac{m+\mu}{\kb T}\right).\label{eqmatched}
\end{equation}
The trivial reference has an identically vanishing odd response. Figure~\ref{fig3}(a) compares the total entropy of the matched states at positive magnetic field. A Landau level contributes most strongly when the chemical potential approaches its energy, where the Fermi occupation is one half. The trivial state distributes the entropy of its two zeroth levels between the two gap edges, while in the Chern state both levels contribute near the same edge. At the gap center the two entropy curves nevertheless coincide, since the entropy kernel is insensitive to the sign of the detuning. This equality establishes that the mass-sign difference alone does not produce a contrast in charge-neutral entropy for the matched spectra.

Figure~\ref{fig3}(b) shows the heat capacity at fixed chemical potential. The factor $x^2$ in its thermal kernel suppresses the response at exact half occupation and generates maxima on either side of a Landau-level energy. Hence a single entropy maximum need not correspond to a heat-capacity maximum at the same chemical potential. Both total thermal observables also contain the contributions of higher Landau levels. In Figs.~\ref{fig3}(c) and \ref{fig3}(d), antisymmetrization removes this common background exactly. The Chern-state entropy exhibits a peak and a dip associated with the two field-reversed positions of the zeroth levels, while the trivial-state contribution vanishes. The additional extrema in the odd heat capacity follow from the finite-detuning structure of its kernel, rather than from additional levels. Both responses vanish at the gap center and reverse sign with the Haldane mass. In the limit of well-resolved zeroth levels, the normalized entropy approaches $\ln2$ at its extremum. This value reflects the entropy of half occupation and does not represent a quantized topological invariant.

\subsection{Thermal scaling, level broadening, and entropy sum rule}
\begin{figure*}[t]
\includegraphics[width=.86\textwidth]{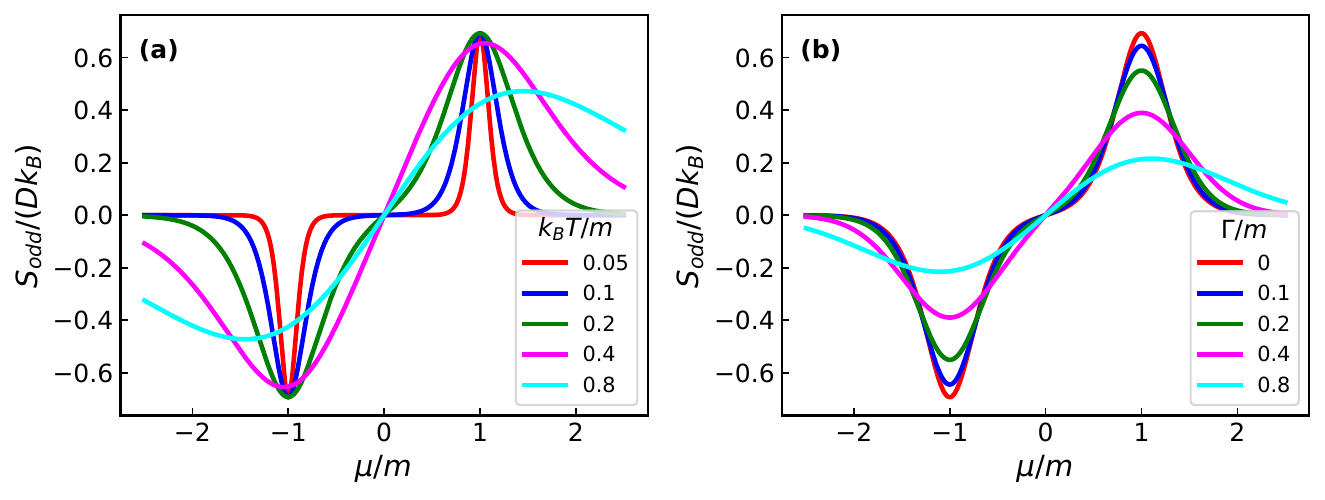}
\caption{(a) Temperature evolution of the matched Chern odd entropy. (b) Gaussian broadening of the levels with $\kb T=0.15m$; legend gives the standard deviation $\gamma/m$. The Gaussian convolution represents phenomenological energy broadening.}
\label{fig4}
\end{figure*}

The normalized field-odd entropy is governed by the ratios of the relevant energy scales to $\kb T$. Figure~\ref{fig4}(a) illustrates the temperature evolution of the matched Chern state. When thermal broadening is small compared with the separation between the field-reversed zeroth levels, the two entropy extrema are well resolved. Increasing temperature broadens each occupation crossover, resulting in increased overlap of the opposite-sign contributions and a reduction in the odd entropy. This evolution occurs without a change in the parent Chern number.

To examine the sensitivity to finite level width, we convolve the entropy of each level with a normalized Gaussian of standard deviation $\gamma$. If the broadening of the paired higher levels is field-even, their cancellation remains exact. Figure~\ref{fig4}(b) shows that increasing $\gamma$ spreads the spectral weight over a wider interval of chemical potential and reduces the peak-to-dip contrast, even at fixed temperature. Although both thermal and energy broadening suppress the response through overlap, the latter is introduced here phenomenologically and does not describe a microscopic disorder potential.
A useful integral constraint follows from the identity $\int_{-\infty}^\infty\sfun(x)dx=\pi^2/3$, which is obtained by integrating the two terms of the entropy kernel over positive detuning and exploiting its evenness. Upon shifting the integration variable separately for the two field orientations in Eq.~(\ref{eqodd}), the first moment of the normalized odd entropy becomes
\begin{equation}
\int_{-\infty}^\infty d\bar\mu\,\bar\mu\,\frac{S_{\rm odd}}{\D\kb}=\frac{\pi^2}{3}\kb T\sum_\tau z_\tau=\frac{2\pi^2}{3}\kb T h.\label{eqmoment}
\end{equation}
The zeroth moment is zero, whereas Eq.~(\ref{eqmoment}) is linear in the effective Haldane mass and independent of $M$. The staggered potential modifies the positions of the individual valley resonances, but its contributions to their signed first moment cancel. The identity remains valid under normalized zero-mean energy convolution. It thus provides an integrated measure of the time-reversal-breaking Dirac mass rather than of the Chern number. The integration is over the full chemical-potential axis of the continuum model; a restricted energy window or deviations from the continuum dispersion can modify the result.

\subsection{Fixed-density ensemble}
At fixed excess carrier density, the field-reversal protocol requires a separate determination of the chemical potential for each field orientation. We solve Eq.~(\ref{eqdens}) before evaluating the entropy. For the matched Chern state, the spectra obey $E_j(-B)=-E_{\bar j}(B)$ as sets. Together with $f(-x)=1-f(x)$, this implies $\mu(-B)=-\mu(B)$ at neutrality and hence $S_N(B)=S_N(-B)$. More generally, $S_N(-B,n_{\rm ex})=S_N(B,-n_{\rm ex})$, so the odd entropy is antisymmetric in excess density. For the matched trivial state, the spectra coincide under field reversal and both the chemical potential and entropy are identical at any fixed density.

\begin{figure*}[t]
\includegraphics[width=.86\textwidth]{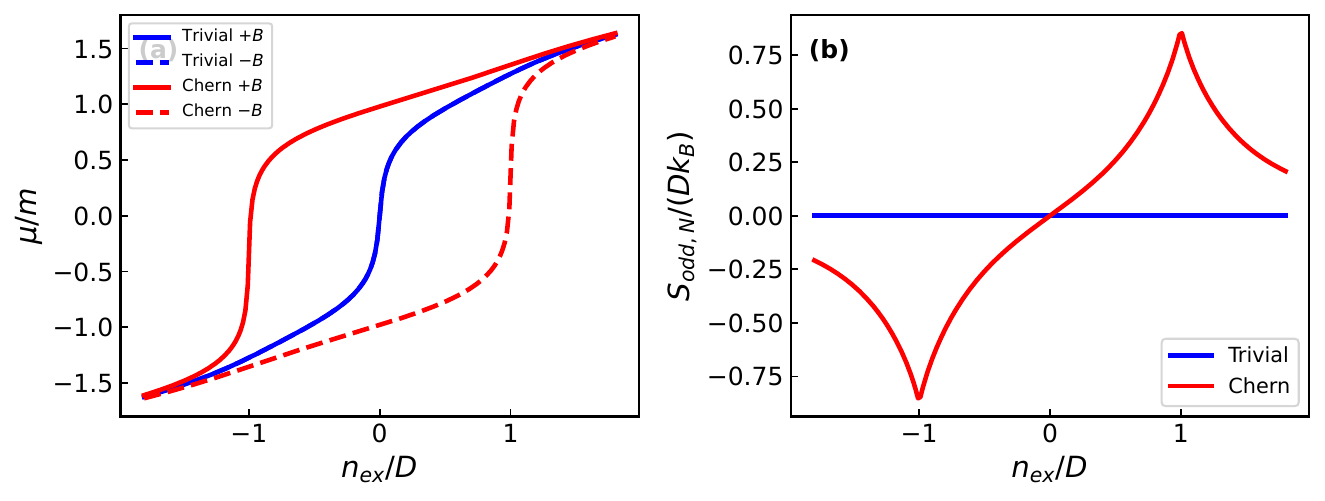}
\caption{(a) Self-consistent chemical potential and (b) fixed-density odd entropy for matched trivial and Chern references at $b=2$, $\kb T=0.2m$. Solid and dashed curves in (a) denote positive and negative magnetic fields. Excess density is defined by Eq.~(\ref{eqdens}).}
\label{fig5}
\end{figure*}

Figure~\ref{fig5}(a) displays the self-consistent chemical potential. In the Chern state, the transfer of the two unpaired levels from one side of the gap to the other under reversal requires a compensating chemical-potential shift to maintain the carrier density. No analogous field-orientation dependence occurs in the trivial state. Figure~\ref{fig5}(b) shows that the fixed-density odd entropy retains opposite-sign extrema, but their positions and line shapes differ from the fixed-$\mu$ result. The difference originates from the redistribution of partial occupations imposed by particle-number conservation. At low temperature, provided the higher levels remain thermally inaccessible, the neutral chemical potential of the Chern state approaches the unpaired level. Thus equality of the field-reversed entropies at neutrality does not imply equality between the fixed-density and fixed-$\mu=0$ ensembles.

\subsection{Density response and relation to the Chern number}
The field-odd grand potential per unit area can be defined without an absolute contribution from the paired valence sea because the higher levels cancel under reversal. With symmetric half-filling subtraction, it is given by
\begin{align}
\Omega_{\rm odd}=-\frac{\D\kb T}{2}\sum_\tau\ln\frac{\cosh[(z_\tau-\bar\mu)/(2\kb T)]}{\cosh[(-z_\tau-\bar\mu)/(2\kb T)]}.
\end{align}
The subtraction gives a per-state potential $-\kb T\ln[2\cosh(x/2)]$. Its chemical-potential derivative yields the difference of Fermi occupations for the two field orientations, $n_{\rm odd}=-\partial_\mu\Omega_{\rm odd}$. At the gap center, $\bar\mu=0$, this reduces to
\begin{equation}
\frac{n_{\rm odd}}{\D}=\frac12\sum_\tau\tau\tanh\left(\frac{d_\tau}{2\kb T}\right).\label{eqstreda}
\end{equation}
In a common insulating gap, the zero-temperature limit of Eq.~(\ref{eqstreda}) is the parent Chern number. The associated weak-field density response is $n_{\rm odd}/B\to eC/h_{\rm P}$. The Maxwell relation $\partial_\mu\mathcal M=\partial_B n$ then gives $\partial_\mu\mathcal M_{\rm even}=eC/h_{\rm P}$ in the same limit. With the Berry-curvature convention adopted here, $\sigma_{xy}=-e^2C/h_{\rm P}$ for $j_x=\sigma_{xy}E_y$. This is the St\v{r}eda relation \cite{streda}, which provides a consistency condition on the regularization rather than a new quantization law.

\begin{figure*}[t]
\includegraphics[width=.86\textwidth]{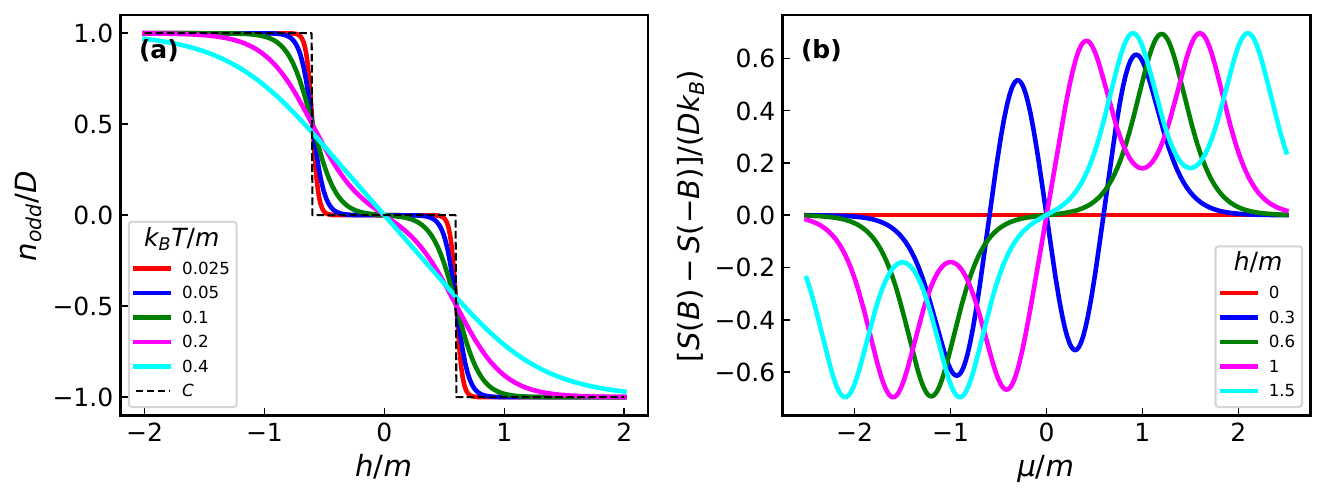}
\caption{(a) Finite-temperature field-odd density at $\bar\mu=0$, $M=0.6m$. The dashed black curve is the parent Chern number in the gapped regions. (b) Isothermal electronic entropy change upon field reversal from $-B$ to $+B$ at fixed $\mu$ for $M=0.6m$, $\kb T=0.15m$. A nonzero response in the time-reversal-broken trivial phase illustrates the absence of topological quantization.}
\label{fig7}
\end{figure*}

Figure~\ref{fig7}(a) shows the evolution of the density response across the parent topological phase boundaries. At finite temperature, the Fermi occupations of the zeroth levels vary smoothly as a mass approaches zero. Consequently the transition between the density plateaus is rounded. On lowering the temperature, the rounding becomes confined to the vicinity of each gap closing, and the response approaches the integer Chern number in the gapped regions. Unlike the density response, the entropy obtained from the temperature derivative of the odd potential is not quantized; it depends on the thermal detuning of the unpaired levels.
\subsection{Field-reversal magnetocaloric response}
At fixed chemical potential, the isothermal electronic entropy change upon field reversal from $-B$ to $+B$ is $\Delta S=2S_{\rm odd}$. Figure~\ref{fig7}(b) shows this entropy change as the effective Haldane mass is varied through the parent phase boundary. Beginning from the time-reversal-symmetric reference, a nonzero $h$ displaces the zeroth-level energies and produces an imbalance between the field orientations. A peak--dip structure develops before the gap closes and persists after the mass inversion. The response changes sign upon reversing $h$ or $\bar\mu$. Its occurrence on both sides of the phase boundary illustrates that the entropy change probes spectral asymmetry rather than a quantized topological index. For the matched Chern reference at $\mu=m$, the low-temperature resolved-level scale is $2\D\kb\ln2$. Under a fixed-density protocol the chemical potential must be determined separately, and the entropy change at neutrality vanishes for the matched states.

To distinguish the isothermal response from an adiabatic caloric effect, consider a quasistatic control parameter $p$ (the magnetic field or signed Floquet mass). At fixed density and other external controls, the electronic Gr\"uneisen parameter is $\Gamma_p=T^{-1}(\partial T/\partial p)_{S,N}=-(\partial_p S)_{T,N}/C_{N,p}$. For a magnetic-field sweep, the Maxwell relation yields $\Gamma_B=-(\partial_T\mathcal M)_{B,N}/C_{N,B}$. The analogous fixed-$\mu$ expression contains $C_{\mu,p}$. For one thermally active level $E_0(p)$ of fixed degeneracy, it reduces to $\Gamma_p=(\partial_p E_0)/(E_0-\mu)$ away from exact half occupation. The apparent singularity coincides with a zero of the single-level heat capacity, where other electronic levels, broadening, and the lattice heat capacity must be included. Conversely, at fixed density an isolated level of fixed degeneracy has a fixed occupation and cannot be assigned this fixed-$\mu$ coefficient. Accordingly, the isothermal entropy changes computed here do not quantify refrigeration efficiency under irradiation.

\subsection{Lattice Floquet topology and range of validity}
We examine the zero-field topological transition independently of the continuum high-frequency approximation by using the honeycomb lattice. Introducing the Brillouin-zone coordinates $u=\bm k\cdot\bm a_1$ and $v=\bm k\cdot\bm a_2$, with $\bm a_{1,2}=a(\pm\sqrt3/2,3/2)$, the matrix elements for $\phi=\pi/2$ are $H_{AB}=-t_1(1+e^{-iu}+e^{-iv})$ and
\begin{equation}
H_{AA}=-H_{BB}=M-\frac{2m_H}{3\sqrt3}[\sin u-\sin v+\sin(v-u)].
\end{equation}
The occupied-band Chern number is obtained from normalized eigenvector overlap links on a periodic mesh \cite{fukui}, using the plaquette orientation consistent with the Berry-curvature convention of Sec.~II. Static calculations on $51\times51$ and $101\times101$ meshes reproduce the three reference phases $C=0,-1,+1$.

We then consider the driven nearest-neighbor lattice with $m_H=0$, retaining the physical bond-dependent Peierls phases. With dimensionless amplitude $\alpha=eA_0a/\hbar$, the time-dependent coordinates are $u(t)=u+\alpha(\sqrt3\cos\omega t/2+3\xi\sin\omega t/2)$ and $v(t)=v+\alpha(-\sqrt3\cos\omega t/2+3\xi\sin\omega t/2)$. After removal of the static orbital embedding phase, the off-diagonal term retains the factor $e^{i\alpha\xi\sin\omega t}$. The one-period evolution operator $U(\mathcal T)=\mathcal T_t\exp[-i\int_0^{\mathcal T}H(t)dt/\hbar]$ is evaluated by a midpoint product of exact $2\times2$ exponentials, and quasienergy gaps are extracted from the principal eigenphases. For $\hbar\omega=8t_1$ and $M=0.015t_1$, the drive frequency exceeds the bare bandwidth. The bound on the evolution angle is smaller than $\pi$, permitting the negative-quasienergy projector to be selected from $i(U-U^\dagger)/2$. The leading high-frequency threshold is $\alpha_c=\sqrt{M\hbar\omega}/(1.5t_1)\simeq0.231$.

\begin{figure*}[t]
\includegraphics[width=.86\textwidth]{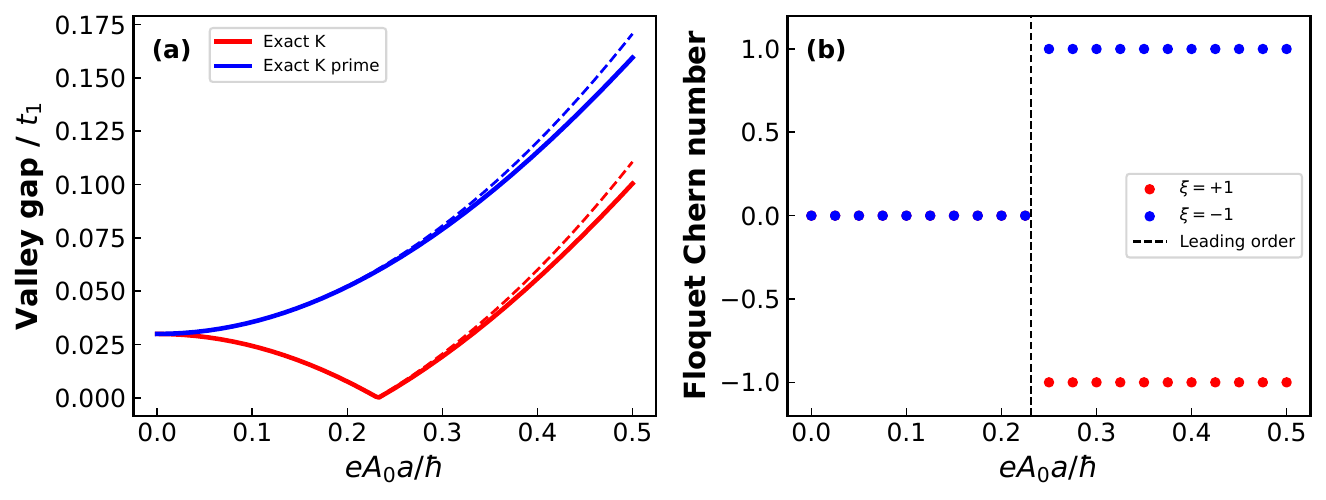}
\caption{Exact zero-field Floquet benchmark for $M/t_1=0.015$, $\hbar\omega/t_1=8$ and $m_H=0$. (a) Exact valley gaps (solid) for $\xi=+1$, compared to leading Dirac high-frequency gaps (dashed). (b) Numerically obtained negative-quasienergy Chern number for both helicities. The dashed vertical line is the leading threshold. The discrete markers resolve the Chern sectors away from the gap closing.}
\label{fig8}
\end{figure*}

Figure~\ref{fig8}(a) compares the valley gaps from the full evolution with those of the leading Dirac approximation. Circular irradiation reduces the gap of one valley while increasing that of the other. The subsequent reopening of the closing valley gap is accompanied by the change in Chern number in Fig.~\ref{fig8}(b), from $C=0$ to $C=-\xi$. Reversing the helicity interchanges the role of the valleys and reverses the Chern number in the light-induced phase. The gap closing and the integer Chern values corroborate the effective Haldane mass mechanism. Mesh and time-step refinements reproduce the Chern numbers away from the transition; the valley gaps are evaluated with 640 time steps per period. This calculation tests the zero-static-field Floquet topology, not the magnetic lattice Floquet spectrum.

For the continuum thermal sums, we retain $n_{\max}=200$ paired levels per valley unless stated otherwise. Increasing the cutoff from 100 to 400 leaves the displayed entropy unchanged within the numerical resolution of the figures. The required cutoff grows as the field decreases or the thermally accessible energy window increases. Beyond the weak-field Dirac approximation, a finite-field lattice calculation with rational magnetic flux or a converged real-space bulk formulation is necessary to quantify corrections due to particle--hole asymmetry and the field dependence of the driven Hamiltonian. Zeeman coupling may also modify the field-reversal cancellation. Neither the phenomenological broadening nor the zero-field lattice calculation includes these corrections. The present thermodynamic description is restricted to effective equilibrium and excludes resonant absorption and nonequilibrium Floquet occupations.

\section{Buckled Xene monolayers: silicene}
To investigate the role of intrinsic SOC in the field-reversal response, we specialize the modified Haldane model to a spin-conserving Kane--Mele Hamiltonian appropriate to silicene. The light-dressed mass in each spin--valley sector is
\begin{equation}
d_{\tau s}=\Delta_z-\tau s\Delta_{\rm SO}-\tau h_F,\qquad h_F=\xi\lambda_\omega,
\end{equation}
where $s=\pm1$ denotes the spin projection, $\Delta_{\rm SO}$ is the intrinsic SOC mass, and $\Delta_z=e\ell E_z$ is the staggered potential induced by the perpendicular electric field, with $\ell$ the half-buckling height. We use $\Delta_{\rm SO}=3.9$ meV, as in Ref.~\cite{shah}, and neglect Rashba SOC, Zeeman coupling, and particle--hole asymmetry. The Chern number of a conserved spin block is $C_s^{\rm block}=\sum_\tau\tau\sgn(d_{\tau s})/2$, and the charge Chern number is the sum over spins. In the absence of irradiation, time reversal requires $C_\uparrow^{\rm block}=-C_\downarrow^{\rm block}$. The QSH phase at $|\Delta_z|<\Delta_{\rm SO}$ is separated from the band-insulating phase by a valley--spin-polarized gap closing at $|\Delta_z|=\Delta_{\rm SO}$. At finite $h_F$, the conditions $d_{\tau s}=0$ define the split phase boundaries, allowing $C=0,\pm1,\pm2$. The QSH-connected region at finite drive retains compensating spin Chern numbers in this spin-conserving model, but time reversal is no longer a protecting symmetry. For $B>0$, the four zeroth levels have energies $z_{\tau s}=s\Delta_{\rm SO}+h_F-\tau\Delta_z$, while the paired levels follow Eq.~(\ref{eqLL}) with the corresponding spin--valley mass.

\begin{figure*}[t]
\includegraphics[width=.86\textwidth]{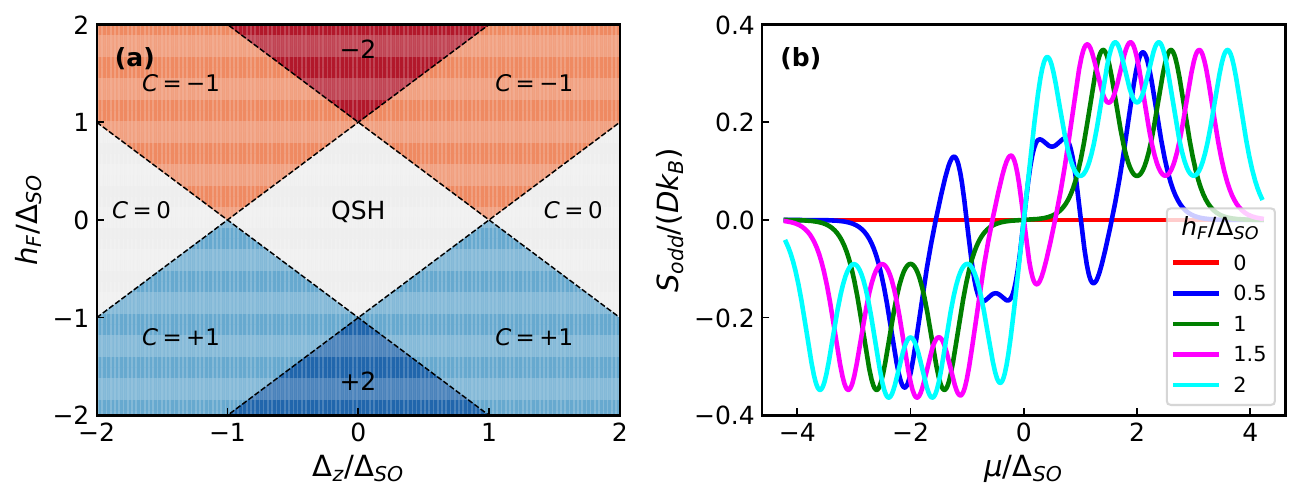}
\caption{(a) Parent spinful charge Chern diagram in the $(\Delta_z,h_F)$ plane with energies scaled by $\Delta_{\rm SO}$. The central spin-conserving QSH-connected region is labeled QSH. (b) Total field-odd entropy for $\Delta_z=0.6\Delta_{\rm SO}$ and $\kb T=0.15\Delta_{\rm SO}$ as the signed Floquet mass is increased. All energies and the entropy normalization are defined within the continuum model.}
\label{fig6}
\end{figure*}

The odd entropy is obtained from Eq.~(\ref{eqodd}) by summing over both valleys and spins. In the absence of irradiation, the contributions of time-reversed sectors cancel. Figure~\ref{fig6}(a) shows the parent charge Chern diagram in the $(\Delta_z,h_F)$ plane. In the central QSH-connected region, the spin Chern numbers are opposite. At intermediate drive strengths, a mass inversion in one spin block can change its Chern number while leaving the other block nontrivial, giving a charge Chern phase of unit magnitude. When both spin blocks carry the same nonzero Chern number, the charge Chern number reaches magnitude two.

Figure~\ref{fig6}(b) shows the evolution of the total odd entropy along a drive sweep at fixed staggered potential. The optical mass displaces the zeroth levels and modifies the overlap of their thermal kernels. The resulting extrema evolve across the topological boundaries, but do not necessarily coincide with them: the entropy is controlled by the level detuning from the chemical potential, whereas the topological boundaries are determined by the vanishing of a Dirac mass. Resolving the individual thermal contributions therefore requires both adequate spectral resolution and a spin- or valley-sensitive measurement. In the spin-conserving approximation a spin-weighted entropy can be defined by weighting each sector by $s$.

\begin{figure*}[t]
\includegraphics[width=.87\textwidth]{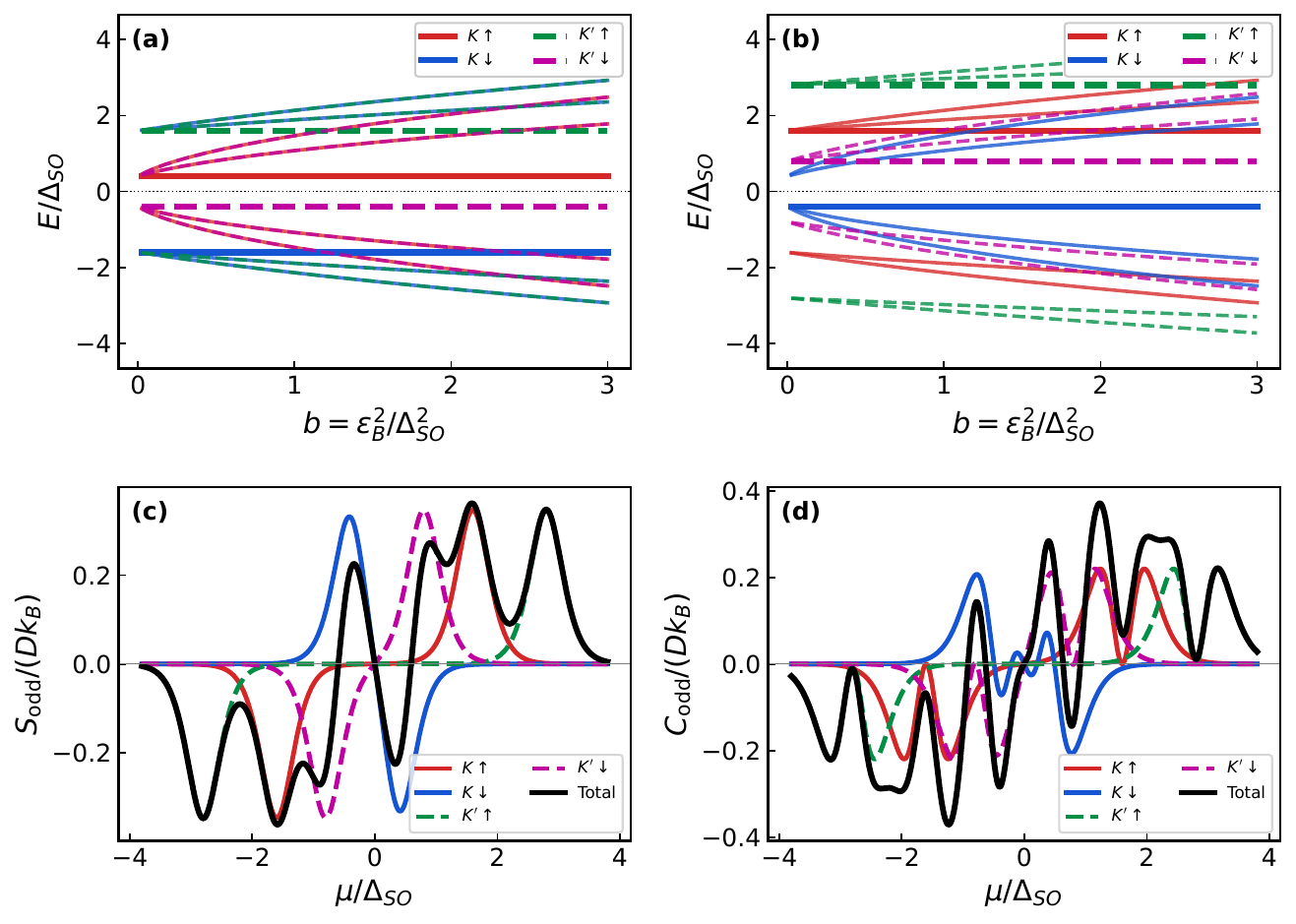}
\caption{Silicene with $\Delta_z=0.6\Delta_{\rm SO}$. (a) Landau levels for $h_F=0$ (QSH parent); (b) for $h_F=1.2\Delta_{\rm SO}$ ($C=-1$ parent). Bold lines mark the zeroth levels, and thin lines show $n=1,2$ on both branches. (c) Spin--valley-resolved field-odd entropy and (d) field-odd heat capacity for $h_F=1.2\Delta_{\rm SO}$ and $\kb T=0.15\Delta_{\rm SO}$. Black curves denote the sum over all sectors.}
\label{figsil}
\end{figure*}
Figure~\ref{figsil}(a) shows the Landau spectrum of the undriven QSH parent. The four zeroth levels form opposite-energy pairs, whereas the paired branches reflect the two distinct absolute values of the spin--valley Dirac masses. The spectral imbalance of an individual sector under field reversal is compensated by that of its time-reversed partner in the total entropy. In Fig.~\ref{figsil}(b), the finite optical mass displaces all positive-field zeroth levels in the same direction while modifying the paired spectra through the squared sector-dependent masses. At the selected drive strength, one spin block remains topologically nontrivial and the other is trivial. The reordering of the levels relative to the gap center is consistent with the mass-inversion boundaries of Fig.~\ref{fig6}(a). The dimensionless field variable $b=\varepsilon_B^2/\Delta_{\rm SO}^2$ permits this comparison without assuming a substrate-dependent Fermi velocity.

Figure~\ref{figsil}(c) resolves the field-odd entropy into the four spin--valley contributions. Each sector produces opposite-sign extrema at the corresponding field-reversed zeroth-level energies. The total response (black curve) is their sum, and its magnitude depends on whether the individual extrema reinforce or cancel one another. Thus even a large sector-resolved signal may be suppressed in the total entropy. Figure~\ref{figsil}(d) displays the corresponding field-odd heat capacity. Its additional structure follows from the finite-detuning maxima of $x^2w(x)$ and should not be interpreted as a contribution from higher Landau levels. In both panels the response remains entirely attributable to the zeroth levels at fixed chemical potential. The first-moment identity generalizes to $\int d\mu\,\mu S_{\rm odd}/(\D\kb)=4\pi^2\kb T h_F/3$, because the intrinsic spin-dependent masses cancel upon summation over spin. The signed optical mass, rather than the intrinsic SOC, therefore determines the integrated field-odd entropy in this approximation.

\section{Transition-metal dichalcogenide monolayers}
\subsection{Spin--valley-dependent scalar offset and Dirac mass}
The low-energy TMDC Hamiltonian differs from the minimal silicene model through a spin--valley-dependent scalar energy shift in addition to the Dirac mass. Using the parametrization of Ref.~\cite{shah}, and including the leading circular-drive correction, we write
\begin{align}
H_{\tau s}^{\rm eff}={}&c_{\tau s}\sigma_0+v_F(\tau\Pi_x\sigma_x+\Pi_y\sigma_y)\nonumber\\
 &+d_{\tau s}\sigma_z,\\
c_{\tau s}={}&\frac{\tau s}{2}(\lambda_c+\lambda_v),\\
d_{\tau s}={}&\frac{E_g}{2}+\frac{\tau s}{2}(\lambda_c-\lambda_v)-\tau h_F.
\end{align}
Here $E_g$ denotes the bare gap parameter, while $\lambda_c$ and $\lambda_v$ are the SOC coefficients associated with the conduction- and valence-band projectors, respectively. The leading Floquet correction modifies the valley-odd mass without changing the scalar offset. In the limit $\lambda_c=0$, the undriven Hamiltonian reduces to the massive Dirac model of Ref.~\cite{xiaoTMD}, also employed in Refs.~\cite{shah,elaitouni_note}. We use the gap and valence SOC parameters of Table I of Ref.~\cite{xiaoTMD}: $(E_g,\lambda_v)=(1.66,0.075)$ eV for MoS$_2$ and $(1.79,0.215)$ eV for WS$_2$. In this convention the valence-band spin splitting at a given valley is $2\lambda_v$. These parameters are obtained from the model fit in Ref.~\cite{xiaoTMD}, rather than from an independent fit to measured spectra. Conduction-band SOC, present in more complete multiband models \cite{liuTMD,kormanyos,kormanyosCorr}, is neglected along with Zeeman coupling and excitonic interactions.

Upon replacing the scalar offset and the Dirac mass in Eqs.~(\ref{eqLL}) and (\ref{eqzero}) by $c_{\tau s}$ and $d_{\tau s}$, respectively, the spin--valley-resolved Landau energies are
\begin{align}
E_{n,\eta}^{\tau s}&=c_{\tau s}+\eta\sqrt{d_{\tau s}^2+n\varepsilon_B^2},\quad n\ge1,\\
E_0^{\tau s}&=c_{\tau s}-\tau\sgn(B)d_{\tau s}.
\end{align}
For positive masses and $B>0$, the zeroth levels at $K$ belong to the valence sector, while those at $K'$ belong to the conduction sector. In the valence-only SOC approximation their energies reduce to $-E_g/2+s\lambda_v+h_F$ and $E_g/2+h_F$, respectively. Field reversal interchanges the valley assignments and reverses the spin of the upper-valence zeroth level. The conduction zeroth levels are spin degenerate only because $\lambda_c$ and Zeeman coupling are neglected. Time reversal enforces cancellation of the total field-odd response at $h_F=0$. In the following, the chemical potential is measured relative to the undriven upper-valence edge $E_v=-E_g/2+\lambda_v$ or the conduction edge $E_c=E_g/2$.

\subsection{Spin--valley-resolved electronic thermodynamics}
Because the scalar offset differs between spin--valley sectors, it must be retained explicitly in the occupation kernel. At fixed chemical potential, antisymmetrizing the entropy with respect to the magnetic field gives
\begin{align}
\frac{S_{\rm odd}}{\D\kb}={}&\frac12\sum_{\tau,s}\left[\sfun\left(\frac{c_{\tau s}-\tau d_{\tau s}-\mu}{\kb T}\right)\right.\nonumber\\
&\left.-\sfun\left(\frac{c_{\tau s}+\tau d_{\tau s}-\mu}{\kb T}\right)\right].\label{eqtmdodd}
\end{align}
The paired higher levels cancel as in the spinless model, provided their energies and widths are field-even. Substitution of $x^2w(x)$ for $\sfun(x)$ gives the odd heat capacity. The first moment with respect to the common chemical potential is independent of $c_{\tau s}$: the scalar offset is the same for the two field orientations within a given sector. Summing over the four sectors yields $4\pi^2\kb T h_F/3$. Thus the integrated response measures the optical mass in this continuum model, even when every Dirac mass retains its original sign.

\begin{figure*}[t]
\includegraphics[width=.87\textwidth]{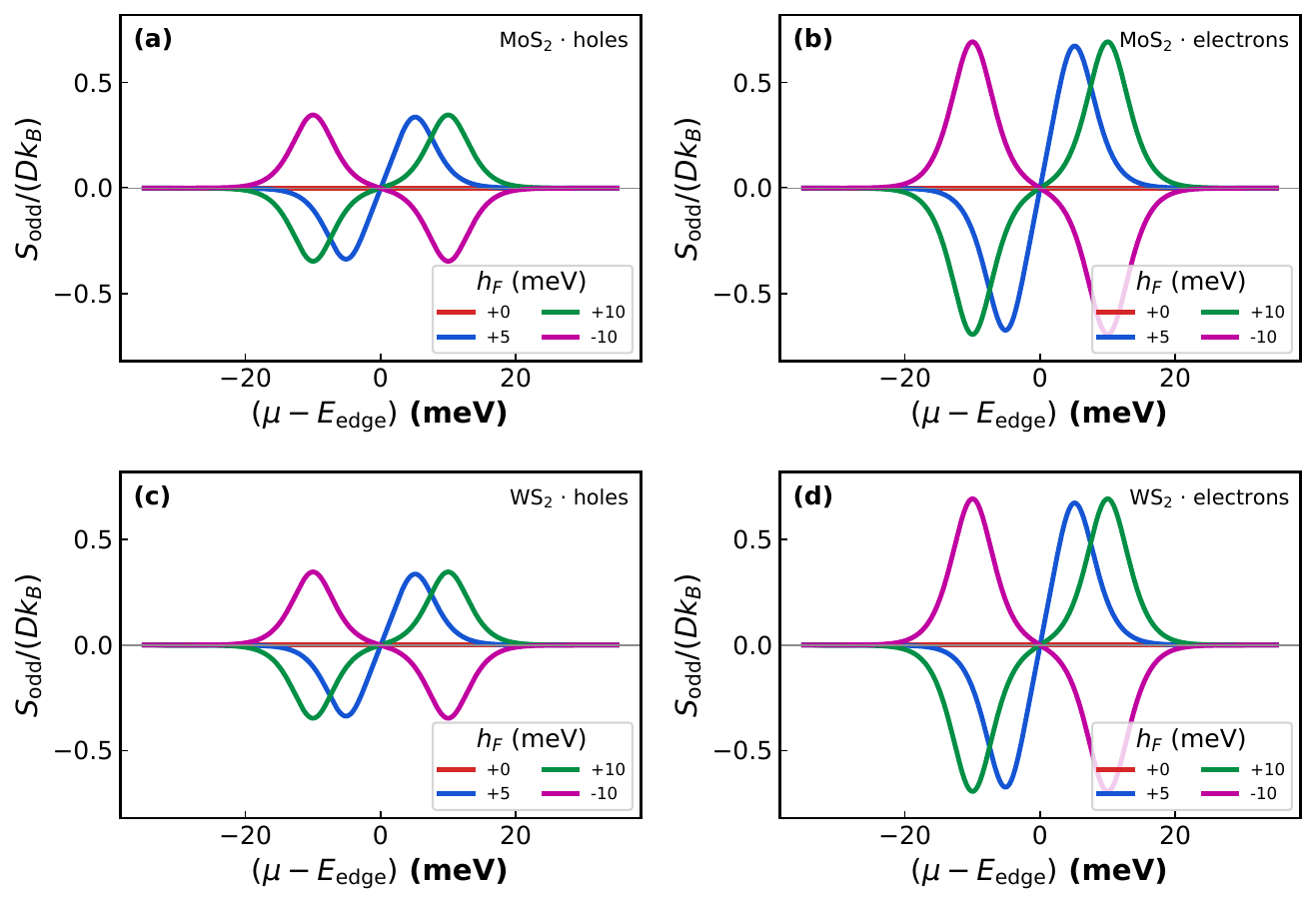}
\caption{Field-odd electronic entropy near the undriven upper valence (left) and conduction (right) edges at $T=20$ K: (a),(b) MoS$_2$, (c),(d) WS$_2$. The signed Floquet mass is given in meV in the legend; chemical potential is measured relative to the appropriate undriven edge. All four spin--valley sectors are included.}
\label{figtmds}
\end{figure*}
Figures~\ref{figtmds}(a) and \ref{figtmds}(c) show the field-odd entropy near the upper valence edge of MoS$_2$ and WS$_2$, respectively. The valence-band SOC exceeds both the thermal energy and the selected optical mass, separating the upper and lower spin-split edges. Within the displayed window, the upper-valence zeroth level dominates, and its valley assignment changes under field reversal. The energies $E_v\pm h_F$ give rise to opposite-sign entropy contributions whose separation increases with the magnitude of the optical mass. When the field-reversed levels are thermally resolved, the normalized extremal entropy approaches $\ln2/2$. The factor of one half reflects the definition of the field-antisymmetric response and the presence of one active spin sector per field orientation.

Figures~\ref{figtmds}(b) and \ref{figtmds}(d) show the corresponding conduction-edge response. In the valence-only SOC model, two spin sectors contribute at the same zeroth-level energy for a given field orientation. Their contributions reinforce one another, giving twice the upper-valence peak magnitude in the resolved-level limit. The enhancement is a multiplicity effect, not an increase of the entropy of an individual state. Reversing the radiation helicity reverses the sign of the total odd response, and the total response vanishes in the absence of irradiation. The similarity of the two materials in edge-relative coordinates follows from the common limiting zeroth-level structure, despite their distinct absolute band-edge energies and paired Landau-level spacings. Full Landau sums with 400 positive-index levels per sector at $|B|=10$ T reproduce Eq.~(\ref{eqtmdodd}) at the tested edges. The illustrative velocities in these checks are $5\times10^5$ m/s for MoS$_2$ and $4.5\times10^5$ m/s for WS$_2$, the latter following the unpublished model of Ref.~\cite{elaitouni_note}; they are independent inputs, not velocities inferred from the hopping parameters of Ref.~\cite{xiaoTMD}.

\begin{figure*}[t]
\includegraphics[width=.87\textwidth]{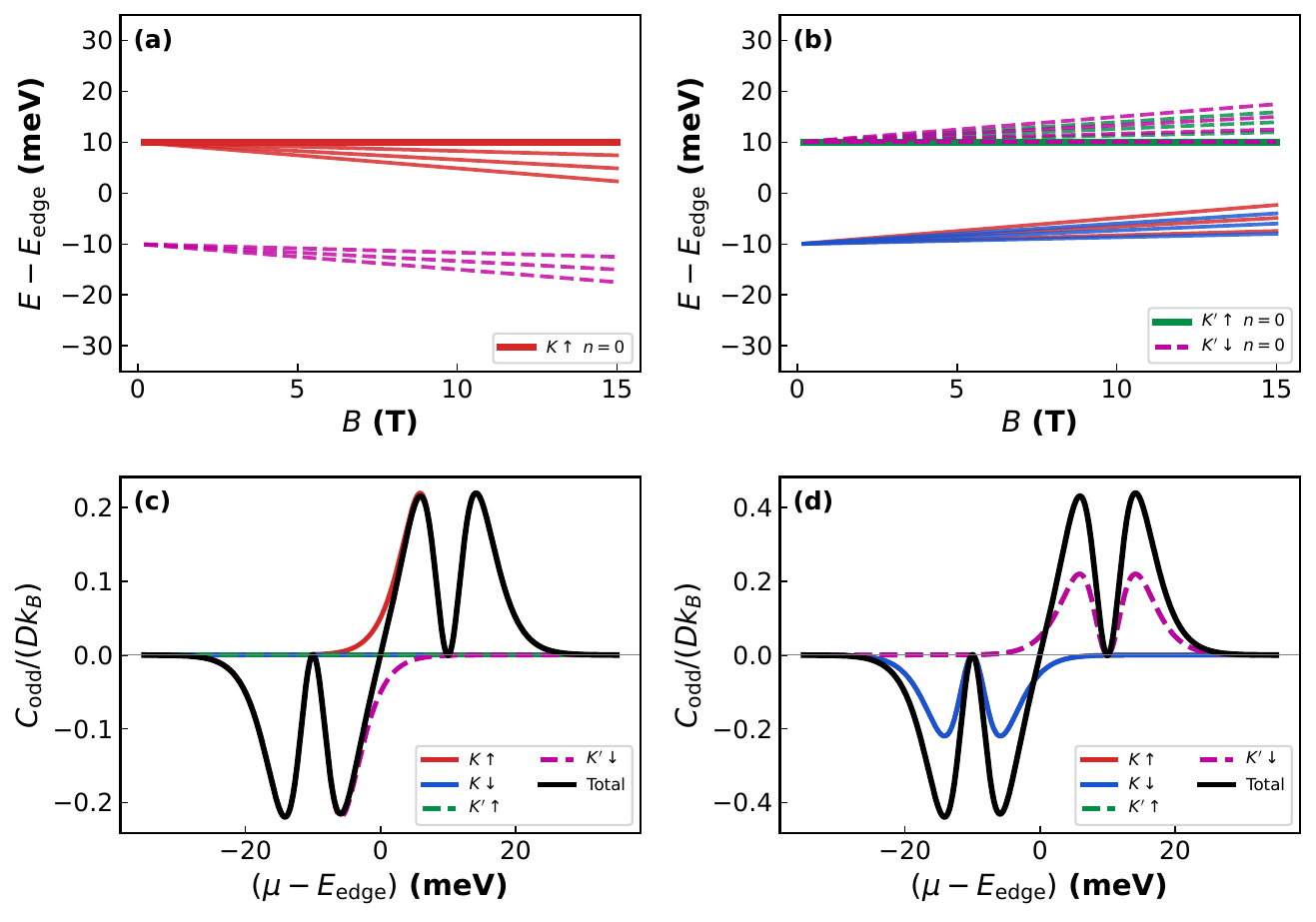}
\caption{WS$_2$ for $h_F=10$ meV. (a),(b) Landau levels near the upper-valence and conduction edges versus positive magnetic field, respectively; bold lines denote $n=0$ and thin lines $n=1,2,3$. (c),(d) Spin--valley-resolved field-odd heat capacity at $T=20$ K near the corresponding edges. Black curves denote the sum over spin and valley. Energy is referenced to the undriven edge in each panel.}
\label{figtmdc}
\end{figure*}
Figure~\ref{figtmdc}(a) shows the Landau spectrum of WS$_2$ near the upper valence edge. The higher valence levels disperse downward with increasing field, reflecting the negative curvature of the valence branch, while the zeroth level remains field independent in energy within the orbital Dirac approximation. The lower spin-split edge lies outside the displayed range. In Fig.~\ref{figtmdc}(b), two zeroth levels coincide at the conduction edge as a consequence of $\lambda_c=0$. The higher conduction branches disperse upward and their field dependence differs among the spin--valley sectors through the distinct Dirac masses. Thus the degeneracy of the conduction zeroth levels does not require identical spacings of the higher Landau levels.

Figures~\ref{figtmdc}(c) and \ref{figtmdc}(d) show the spin--valley-resolved field-odd heat capacity near the corresponding edges. In panel (c), the response is dominated by the two upper-valence sectors exchanged by field reversal. In panel (d), the two spin channels at the conduction edge reinforce one another for each orientation. The signed contributions at the field-reversed level positions are superposed with the additional extrema of the heat-capacity kernel. These features reflect thermal detuning rather than additional Landau-level resonances. The spectral asymmetry evident in the upper panels thus governs the thermal response in the lower panels. The isothermal entropy change at fixed chemical potential is again $2S_{\rm odd}$. Finite conduction-band SOC or Zeeman splitting can lift the ideal zeroth-level degeneracy and modify the peak ratio; a field-dependent Zeeman shift can also prevent exact cancellation of the higher levels in an individual spin sector.

Throughout the selected TMDC parameter range, all Dirac masses remain positive and the zero-field parent is topologically trivial. The nonzero odd entropy therefore originates from light-induced spectral asymmetry rather than a Chern transition. Extrapolating the leading Floquet mass to values comparable to the large intrinsic TMDC gap would require reassessing the validity of the high-frequency, weak-amplitude expansion. The signed optical masses used here characterize illustrative effective Hamiltonians; their realization at specified pump frequencies and intensities requires an independent analysis of absorption and thermalization. The calculated electronic entropy imbalance should not be interpreted as a prediction of net optical cooling.

\section{Conclusions}
We have investigated the magnetothermodynamic response of Haldane-type Dirac materials within an effectively thermalized, off-resonant Floquet description. At fixed chemical potential, antisymmetrization with respect to a perpendicular magnetic field eliminates the contributions of paired higher Landau levels and isolates the spectral asymmetry of the zeroth levels. In the equal-gap comparison of trivial and Chern insulators, entropy and heat capacity at the gap center do not distinguish the two phases. Finite doping reveals an odd thermal response in the Chern reference, and its first entropy moment is proportional to the effective Haldane mass. At fixed excess density, chemical-potential readjustment restores equality of the field-reversed entropies at neutrality. The regularized density response, unlike the entropy, recovers the parent Chern number in the low-temperature insulating limit, in agreement with the St\v{r}eda relation.

The extension to silicene reveals how the staggered potential, intrinsic SOC, and optical mass redistribute the thermal contributions of the four spin--valley sectors across the parent phase diagram. In MoS$_2$ and WS$_2$, the scalar SOC offsets and zeroth-level multiplicities yield a twofold conduction-to-upper-valence entropy peak ratio in the resolved-level, valence-only SOC limit. This response occurs without a Chern transition, demonstrating that field-odd entropy is a spectral-asymmetry diagnostic rather than a topological invariant. The independent zero-field lattice Floquet calculation corroborates the light-induced Chern switching of the generic Haldane model. The scope of these results is set by the weak-field Dirac approximation, the neglect of additional spin-dependent magnetic couplings, and the assumption of effective thermalization. Finite-field lattice corrections and driven-state occupations beyond this limit remain to be established.

\end{document}